\documentclass[conference]{IEEEtran}
\IEEEoverridecommandlockouts
\usepackage{cite}
\usepackage{amsmath,amssymb,amsfonts}
\usepackage{algorithmic}
\usepackage{graphicx}
\usepackage{textcomp}
\usepackage{xcolor}
\def\BibTeX{{\rm B\kern-.05em{\sc i\kern-.025em b}\kern-.08em
    T\kern-.1667em\lower.7ex\hbox{E}\kern-.125emX}}

\begin{document}

\title{HuffEdge: A Resource-Efficient FPGA Accelerator for Memory-Bound LLM Inference via Entropy-Aware Quantization and Huffman Coding
}

\author{
\IEEEauthorblockN{
Ehsan Shaafi, AmirMahdi Zeighami, Hossein Moghim,\\
Mahdi Shabany, and Matin Hashemi}
\IEEEauthorblockA{
\textit{Sharif University of Technology}\\
Tehran, Iran}
}

\maketitle

\begin{abstract}
The growing size of large language models creates big demands on memory bandwidth and data transfer, which makes it challenging to infer them on edge and embedded platforms with limited memory bandwidth, such as FPGAs. During the inference phase, LLMs need to load entire model weights over and over. Thus, data reuse is low, and the memory bandwidth is the main bottleneck. Low-bit quantization helps, but fixed-length quantization does not take redundancy into account, which leads to inefficient model compression leading. In this paper, we introduce Huff-Edge LLM, a hardware-software co-design framework using entropy-aware quantization and Huffman coding to accelerate LLMs on edge and embedded FPGAs. On the algorithm side, an entropy-regularized quantization scheme is proposed that reduces both the quantization error and the expected number of bits needed to encode the weights. Accuracy is then restored through knowledge distillation. On the hardware side, a parallel Huffman decoding engine and a balanced weight-packing strategy tackle the sizes of encoded weights while keeping decoding latency. The architecture of the hardware accelerator uses resource-sharing and a novel work-balance scheduling method to prevent underutilization. In our experiment on Llama-3.2-1B, the average encoded weight length is 3.08 bits, cutting the amount of weight storage and data transfer between the FPGA and off-chip memory by about 23\% compared to the usual 4-bit weights, and the model reaches a perplexity of 12.38 on the WikiText-2 dataset.
\end{abstract}


\section{Introduction}

Large Language Models have demonstrated remarkable capabilities across a wide range of natural language processing (NLP) tasks, including text generation, machine translation, question answering, and complex reasoning. The deployment of LLMs on edge and embedded devices has become attractive due to growing demand for decentralized and locally accessible artificial intelligence. Edge inference enables applications to operate without continuously relying on cloud infrastructure, making it particularly relevant for environments with limited network connectivity and strict data privacy requirements.  These capabilities are particularly valuable in applications such as autonomous systems, robotics, mobile computing, and the industrial Internet of Things (IoT). However, deploying LLMs in such environments remains challenging due to the limited memory capacity, bandwidth, and computational resources of edge platforms.

\begin{figure}[htbp]
    \centering
    \includegraphics[width=0.95\columnwidth]{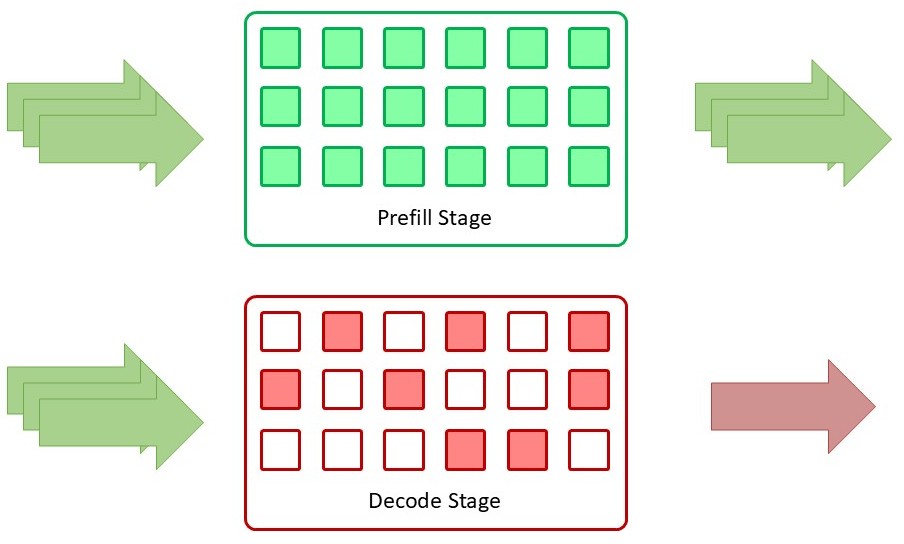}
    \caption{Memory-Bound vs. Compute-Bound LLM Inference}
    \label{fig:memory_compute}
\end{figure}

As illustrated in Fig.~\ref{fig:memory_compute}, LLM inference generally consists of two execution stages: prefill and autoregressive decoding. During the prefill stage, multiple input tokens are processed simultaneously, enabling data reuse through matrix-matrix multiplications resulting in a computation-bound workload. In contrast, during the decoding stage, output tokens are generated sequentially, and the corresponding computations are primarily performed through vector-matrix multiplications, and the decoding stage is a single-batch execution phase. Consequently, model weights must be loaded repeatedly from off-chip memory with constrained bandwidth and size, which limits data reuse. Thus, memory bandwidth is the main bottleneck of the decoding stage rather than computational capability~\cite{squeezellm}. Therefore, increasing the number of processing elements to enhance parallelization does not necessarily lead to a speed-up in the decoding phase without improvement in weight compression. This limitation is particularly critical for embedded field-programmable gate arrays (FPGAs), where both external memory bandwidth and on-chip hardware resources are constrained~\cite{hummingbird,flightllm}.

Consequently, reducing the amount of data that must be stored and transferred during inference is essential to improve the feasibility of LLM deployment on such platforms. Different model compression methods such as quantization, pruning, and low-rank decomposition have been investigated to reduce model size and memory traffic. Post-training quantization (PTQ) has emerged as an effective method to reduce model size without requiring excessive retraining. In particular, quantization methods such as GPTQ~\cite{gptq} enable weights to be represented using low-bit integers while maintaining acceptable model accuracy. Nevertheless, more aggressive methods for sub-4-bit post-training quantization methods for LLMs offer considerable quantization error which leads to significant performance degradation. Besides that, conventional quantization methods are based on fixed-length representations assigning an identical bit-width to all quantization symbols regardless of their occurrence probabilities. Hence, the statistical redundancy inherent in quantized weight distributions remains underexploited.

To resolve these challenges, we present Huff-Edge LLM. A resource-efficient algorithm-hardware co-design methodology for FPGA-based LLM accelerators. On the algorithm side, we extend GPTQ by adding a rate-regularization term to its Hessian-based optimization objective function. The proposed method encourages the quantization procedure to reduce the entropy of quantized weights. Thus, the weights would be efficiently coded with lower total bits. A knowledge distillation-based optimization procedure compensates for the accuracy degradation caused by entropy regularization while preserving the compressed weight representation. At the hardware side, Huff-Edge introduces a balanced weight-packing scheme that organizes variable-length codewords into parallel decoding streams to minimize workload imbalance and avoid additional alignment metadata. A parallel Huffman
decoding architecture reconstructs the quantized weights from the compressed weights loaded from external DDR memory. Furthermore, a parallel architecture manages data movement between the parallel decoder and processing elements to preserve resource utilization. By combining weight packing and resource sharing, Huff-Edge ensures that algorithmic compression gains lead to improved accelerator latency in the presence of hardware limitations such as memory bandwidth.

The main contributions of this work are summarized as follows:

\begin{itemize}
\item An entropy-aware post-training quantization framework that incorporates an entropy-aware penalty into the GPTQ optimization objective function, jointly considering quantization distortion and weight compressibility. Furthermore, a knowledge distillation-based method is integrated with quantization to compensate for performance degradation due to quantization.
\item A hardware-oriented weight-packing methodology that balances the workload in order to minimize padding overhead and eliminate additional alignment metadata.
\item A resource-efficient FPGA accelerator consisting of parallel FSM-based Huffman decoders and a shared matrix-vector multiplication engine which utilizes resource sharing and workload balancing to reduce redundant hardware allocation and improve PE utilization.
\end{itemize}

\section{Background and Related Work}

\subsection{LLM Architecture and Computational Characteristics}

\begin{figure}[htbp]
    \centering
    \includegraphics[width=0.6\columnwidth]{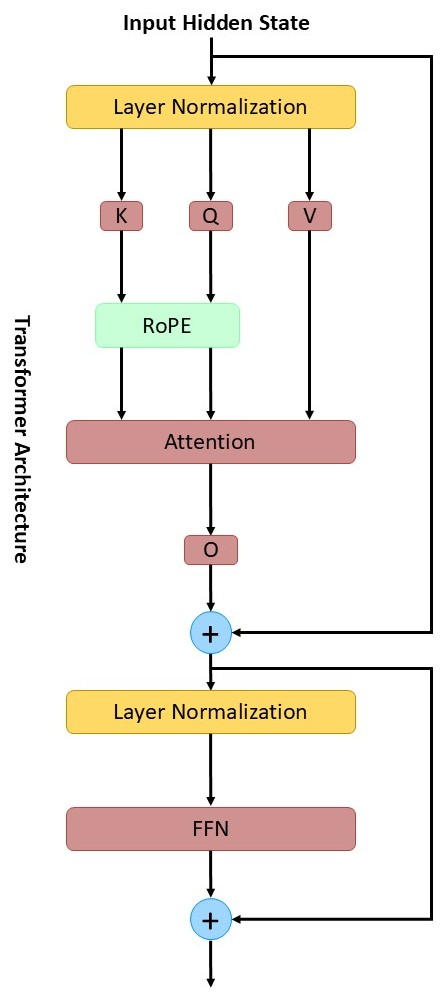}
    \caption{Simplified architecture of a Llama Transformer block.}
    \label{fig:transformer_block}
\end{figure}

As illustrated in Fig.~\ref{fig:transformer_block}, a Transformer block consists of an attention module and a feed-forward network (FFN), connected through residual paths and normalization layers. The attention module includes query (Q), key (K), and value (V) projections, followed by rotary positional embedding (RoPE), attention computation, and an output projection (O). The FFN typically consists of multiple linear transformations and nonlinear activation functions. The red-highlighted blocks in Fig.~\ref{fig:transformer_block} represent the major computational components of the Transformer block, which involve extensive matrix--vector multiplication (GEMV) operations during autoregressive decoding. In particular, the Q, K, and V projections, output projection, and FFN linear layers account for a substantial portion of the model's parameters and computational workload.

During autoregressive decoding, the main computation is GEMV, and one token is generated at each iteration. Given a weight matrix ($\mathbf{W}$) and an input activation vector ($\mathbf{x}$), the resulting output is computed as ($\mathbf{y}=\mathbf{W}\mathbf{x}$). Unlike general matrix-matrix multiplications, weight reuse is limited in GEMV, which leads to lower arithmetic intensity. Therefore, model weights
need to be read repeatedly from external memory and memory bandwidth is the major bottleneck of inference speed.

Furthermore, the key-value (KV) cache stores key and value representations of processed input token resulted by prefill stage to avoid recomputing them during autoregressive decoding stage. Although the KV cache introduces additional memory requirements that increases with sequence length, model weights transfers remain a major source of memory traffic during the decoding stage~\cite{squeezellm,saa}. Therefore, model weight compression leads to loading weights faster and provides an effective approach to alleviating the memory-bandwidth bottleneck and improving the efficiency of LLM acceleration.

\subsection{Low-Bit Quantization}

Quantization is a model compression technique which reduces the number of representation bit of model parameters to decrease storage requirements and memory traffic. Existing quantization approaches can be categorized into quantization-aware training (QAT) and post-training quantization (PTQ). QAT integrates quantization into the training process, whereas PTQ applies quantization to a pre-trained model. PTQ does not need extensive retraining, making it attractive for large-scale neural networks.

In uniform affine quantization, each weight is represented with a symbol which is mapped to its corresponding floating-point value. The quantized value of a floating-point value is represented by
\begin{equation}
    q = \operatorname{clip}(\operatorname{round}(w/s) + z, 0, 2^b - 1),
    \label{eq:uniform_quantization}
\end{equation}
where $b$ denotes the quantization bit width, $s$ is the scaling factor, and $z$ is the zero point. The corresponding dequantized value is obtained as
\begin{equation}
    \hat{w} = s(q-z).
    \label{eq:weight_reconstruction}
\end{equation}

Several PTQ techniques have been proposed to mitigate the accuracy degradation associated with low-bit quantization. GPTQ~\cite{gptq} employs approximate second-order information to minimize layer-wise reconstruction errors by sequentially quantizing weights and compensating for the resulting errors through updates to the remaining unquantized weights. SqueezeLLM~\cite{squeezellm} adopts sensitivity-aware nonuniform quantization and dense-and-sparse decomposition to preserve sensitive weight values under aggressive compression.

Nevertheless, conventional low-bit quantization primarily optimizes numerical reconstruction accuracy under a predefined bit-width constraint. Consequently, every quantization symbol occupies an identical number of bits, regardless of its occurrence probability. This representation overlooks the statistical redundancy of quantized weights, providing an opportunity for additional compression through entropy coding.

\subsection{Entropy-Aware Weight Compression}

Uncertainty associated with a discrete probability distribution is define as information entropy. It provides a theoretical lower bound on the average encoding length for lossless symbol-wise compression. Given a quantized weight distribution with $K$ possible symbols, its entropy is expressed as

\begin{equation}
    H(Q)=-\sum_{k=0}^{K-1}p_k\log_2(p_k),
    \label{eq:weight_entropy}
\end{equation}

Where $p_k$ denotes the occurrence probability of the $k$-th quantization symbol.

The maximum entropy in a $b$-bit quantization scheme is $b$ bits per symbol when the occurrence probability of all values is the same. However, quantized LLM weights generally do not follow uniform distributions, which leads to an entropy lower than their nominal representation width.

Huffman coding exploits this property by constructing a prefix-free variable-length codebook according to the occurrence probability of each symbol. Shorter codes are assigned to more frequently occurring symbols, whereas longer codewords are assigned to less-frequent symbols. The average bits per weight is expressed by

\begin{equation}
    L_{\mathrm{avg}}=\sum_{k=0}^{K-1}p_k l_k,
    \label{eq:average_code_length}
\end{equation}

Where $l_k$ represents the corresponding codeword length assigned to the $k$-th symbol. For binary Huffman coding, the average bits per weight satisfies.
\begin{equation}
    H(Q) \leq L_{\mathrm{avg}} < H(Q) + 1.
    \label{eq:huffman_bound}
\end{equation}

Prior works have investigated entropy-aware quantization for efficient LLM inference. Huff-LLM~\cite{huffllm} employs lossless compression of floating-point weights and maintains compressed weights in external memory, leading to memory reduction and data transfers from external memory. Neural Weight Compression~\cite{nwc} formulates model compression as a learned coding problem, investigating entropy-constrained quantization and learned transformations to improve the accuracy-compression tradeoff.

More recently, Chen et al.~\cite{saa} proposed an entropy-constrained quantization (ECQ) method that enlarges quantization intervals in densely populated weight regions while preserving outliers through nonlinear quantization levels. This approach simultaneously reduces weight entropy and increases zero-valued sparsity, achieving an average encoded length of approximately 3 bits per weight. Similarly, LazyWeights~\cite{lazyweights} improves weight compressibility
through modifications to the quantization grid within existing low-bit formats and subsequently applying Huffman coding.

These approaches demonstrate that compression efficiency depends not only on the entropy coding algorithm but also on the distribution generated by the quantizer. Accordingly, jointly considering quantization distortion and encoding rate provides a systematic approach to improving weight compressibility without directly reducing the nominal quantization bit width.

\subsection{Hardware-Oriented Huffman Decoding}

Despite its compression efficiency, Huffman coding introduces considerable challenges for hardware implementation. Since Huffman codewords have variable lengths, the starting position of each codeword depends on the termination position of its predecessor. This dependency limits the parallelism of conventional sequential Huffman decoders.

A common approach to increasing decoding throughput is to partition compressed data into multiple independently decodable streams. Nevertheless, the nonuniform distribution of codeword lengths causes variations in the total encoded length of individual streams, even when they contain an identical number of symbols. Consequently, parallel decoders may complete their assigned workloads at different times, resulting in idle decoding resources and inefficient utilization of the memory interface.

Several hardware architectures have been proposed to address these limitations. Ecco~\cite{ecco} integrates a pipelined parallel Huffman-based decompression mechanism into the GPU memory hierarchy to accelerate compressed data accesses. However, fine-grained memory alignment can introduce considerable padding overhead, reducing the effective compression ratio.

To reduce this overhead, the channel-parallel Huffman decoder (CPHD) proposed by Chen et al.~\cite{saa} combines interchannel and intrachannel decoding parallelism while restricting alignment to channel boundaries. Within each channel, speculative decoding identifies valid codeword boundaries across consecutive data blocks. LazyWeights~\cite{lazyweights}, in contrast, partitions weight matrices into independent interleaved decoding streams and employs per-tile lane offsets to facilitate parallel access to compressed weights.

These challenges motivate a hardware architecture that jointly considers compressed data organization, decoding parallelism, and computational resource allocation. In particular, achieving balanced workloads across parallel decoding streams should not require
extensive padding, clipping, or additional alignment information, as these operations introduce unnecessary overhead and reduce the effective compression efficiency. The proposed approach addresses this issue through a balanced weight-packing methodology that distributes encoded data across parallel streams while requiring only a very small amount of additional metadata. Furthermore, instead of relying on extensive hardware replication to accommodate decoding parallelism, a lightweight architecture with shared computational resources is employed to efficiently utilize the available decoding throughput. This combination enables efficient compressed weight delivery while minimizing both data-management overhead and FPGA resource consumption.

\subsection{Hardware Accelerators for LLM Inference}

Several specialized hardware architectures have been proposed to improve the computational and memory efficiency of LLM inference. FPGAs provide a flexible platform for such accelerators due to their configurable logic, heterogeneous on-chip memory resources, and dedicated digital signal processing (DSP) blocks.

FlightLLM~\cite{flightllm} exploits configurable sparse DSP chains and mixed-precision computation to improve computational efficiency and memory bandwidth utilization. Hummingbird~\cite{hummingbird} targets resource-constrained embedded FPGAs through a resource-efficient architecture and memory management strategies designed to accommodate large models. AccLLM~\cite{accllm} combines model compression, low-bit quantization, and a reconfigurable computing engine to support efficient long-context inference.

Other accelerators primarily focus on reducing arithmetic complexity. AxCore~\cite{axcore} replaces conventional floating-point multiplication with approximate addition-based operations, improving computational density. SeVeDo~\cite{sevedo} employs a heterogeneous computing architecture that separates precision-sensitive low-rank components from low-bit residual computations to balance hardware efficiency and model accuracy.

Among entropy-based accelerators, Huff-LLM~\cite{huffllm} integrates lightweight lossless decompression into existing computational architectures. The sparsity-aware accelerator (SAA) proposed by Chen et al.~\cite{saa} combines entropy-constrained quantization, parallel Huffman decoding, and sparsity-aware computation. Its computational architecture exploits quantization-induced sparsity through zero-skipping and outlier compensation. LazyWeights~\cite{lazyweights} instead integrates a dedicated Huffman decompression unit between external memory and the GPU cache hierarchy, allowing existing computational kernels to remain unchanged.

In contrast to these approaches, HuffEdge focuses on the joint optimization of compressed weight organization, decoding parallelism, and computational resource allocation for memory-bound FPGA inference. Specifically, rather than directly coupling each parallel decoder to a dedicated processing element, HuffEdge decouples decoding parallelism from computational parallelism and employs balanced weight packing to mitigate workload variations across decoding streams. This organization is intended to reduce the hardware resources required to sustain the available weight-transfer throughput while preserving the storage and bandwidth advantages of entropy-coded weights.

\section{Entropy Weight Compression}
\label{sec:entropy_compression}

\begin{figure*}[t]
    \centering
    \includegraphics[width=0.95\textwidth]{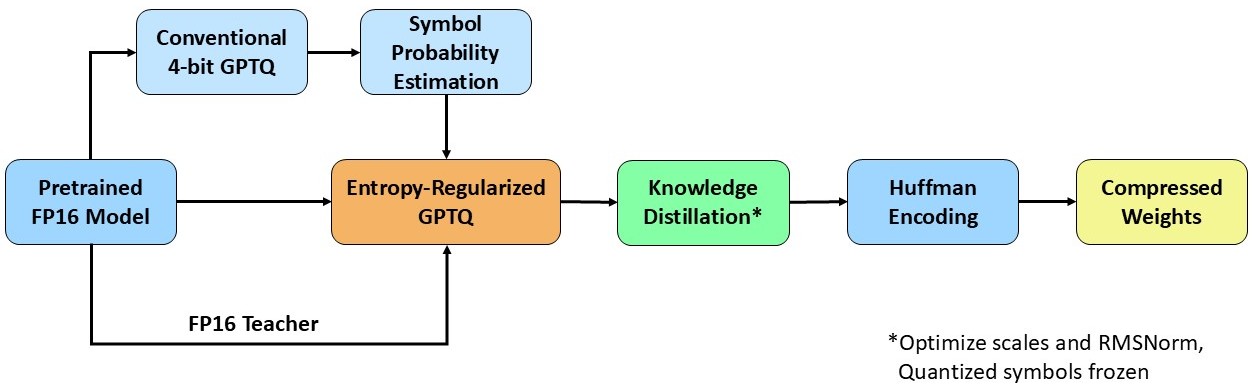}
    \caption{Overview of the proposed entropy weight 
    compression framework in HuffEdge.}
    \label{fig:entropy_compression}
\end{figure*}

Conventional low-bit quantization methods primarily minimize 
quantization distortion without explicitly considering the 
statistical properties of the resulting quantized weight 
distribution. Although Huffman coding can exploit the 
remaining statistical redundancy, its compression efficiency 
is highly dependent on the distribution of quantization 
symbols. To address this limitation, HuffEdge introduces 
an entropy-aware weight compression framework that jointly 
considers quantization distortion and encoding cost while 
preserving the underlying 4-bit numerical representation. Fig.~\ref{fig:entropy_compression} illustrates the proposed entropy weight compression framework, which integrates rate-regularized quantization, knowledge distillation-based accuracy recovery, and lossless Huffman encoding.

\subsection{Entropy-Regularized Quantization}

The proposed quantization framework extends the conventional 
GPTQ algorithm by incorporating a rate-regularization term 
into its Hessian-based optimization objective. Initially, 
conventional 4-bit GPTQ is applied to the pretrained model 
to estimate the occurrence probabilities of the 16 
quantization symbols. Given the occurrence count $n_k$ 
of the $k$th symbol, its probability is estimated as

\begin{equation}
    p_k = \frac{n_k+1}{N+16},
    \label{eq:symbol_probability}
\end{equation}

where $N$ denotes the total number of quantized weights. 
The additional unit count prevents zero-probability symbols. 
The corresponding information-theoretic encoding cost is 
defined as

\begin{equation}
    R_k = -\log_2(p_k).
    \label{eq:encoding_cost}
\end{equation}

Instead of selecting quantization symbols solely according 
to their reconstruction errors, the proposed method 
incorporates their expected encoding costs into the 
selection process. Accordingly, the modified quantization 
objective is formulated as

\begin{equation}
    q^{*} =
    \underset{k\in\{0,\ldots,15\}}{\arg\min}
    \left[
        \frac{(w-s(k-z))^2}{d_j^2}
        + \lambda \mu R_k
    \right],
    \label{eq:entropy_gptq}
\end{equation}

where $w$ denotes the weight being quantized, $s$ and $z$ 
represent the quantization scale and zero-point, respectively, 
$d_j$ is the diagonal factor used in GPTQ error compensation, 
$\lambda$ controls the strength of rate regularization, and 
$\mu$ is a matrix-specific normalization factor that accounts 
for differences in distortion magnitude across weight matrices.

This formulation encourages the selection of frequently 
occurring quantization symbols, even when alternative symbols 
provide slightly lower reconstruction errors. The resulting 
nonuniform symbol distribution improves weight compressibility 
while retaining the original 4-bit computational representation. 
Furthermore, GPTQ's sequential error compensation mechanism 
is preserved to mitigate the accumulated quantization distortion.

\subsection{Knowledge Distillation-Based Accuracy Recovery}

Although increasing the rate-regularization coefficient 
improves weight compressibility, it may introduce considerable 
model performance degradation. To mitigate this limitation, 
a knowledge distillation-based optimization procedure is 
employed, using the original FP16 model as the teacher and 
the entropy-regularized quantized model as the student.

The training objective combines the conventional next-token 
prediction loss with a knowledge distillation loss:

\begin{equation}
    \mathcal{L}_{\mathrm{total}} =
    \alpha \mathcal{L}_{\mathrm{NLL}} +
    (1-\alpha)\mathcal{L}_{\mathrm{KD}},
    \label{eq:distillation_loss}
\end{equation}

where $\mathcal{L}_{\mathrm{NLL}}$ denotes the negative 
log-likelihood loss, $\mathcal{L}_{\mathrm{KD}}$ represents 
the distillation loss, and $\alpha$ is set to 0.45. To reduce 
training overhead, the distillation process considers the 
teacher's 32 most probable tokens together with the remaining 
probability mass.

During the selected refinement procedure, the quantized 
weight symbols remain fixed, while the group-wise 
quantization scales and RMSNorm parameters are optimized. 
Consequently, model accuracy can be recovered without 
altering the quantized weight distribution or increasing 
the average Huffman encoding length. Moreover, this procedure 
preserves the original GPTQ representation without introducing 
additional inference-time computational operations.

\subsection{Huffman Encoding}

Following accuracy recovery, Huffman coding exploits the 
optimized symbol distribution by assigning variable-length 
codewords according to symbol occurrence probabilities. 
The resulting compressed representation is subsequently 
organized for parallel hardware decoding.

Experimental evaluation on Llama-3.2-1B demonstrates that 
the proposed entropy-aware quantization achieves an average 
Huffman encoding length of 3.0806 bits per weight at 
$\lambda=0.34$. The subsequent knowledge distillation 
procedure reduces WikiText-2 perplexity from 28.9491 to 
12.3834 without increasing the encoding length. Compared 
with conventional fixed-length 4-bit GPTQ, the proposed 
framework reduces the quantized weight payload by 
approximately 23\%, thereby decreasing both weight storage 
requirements and the required weight-transfer bandwidth 
at a given inference throughput.

\section{Proposed HuffEdge Hardware Architecture}
\label{sec:huffedge_architecture}

\subsection{Architecture Overview}

The proposed HuffEdge architecture exploits the reduced weight 
representation obtained through the entropy weight compression 
framework presented in Section~\ref{sec:entropy_compression}. Model weights are stored in 
their encoded representation in external memory and decoded during 
inference, reducing both memory occupancy and weight-transfer 
requirements without altering the underlying quantized arithmetic 
operations.

\begin{figure}[!t]
    \centering
    \includegraphics[width=\columnwidth]{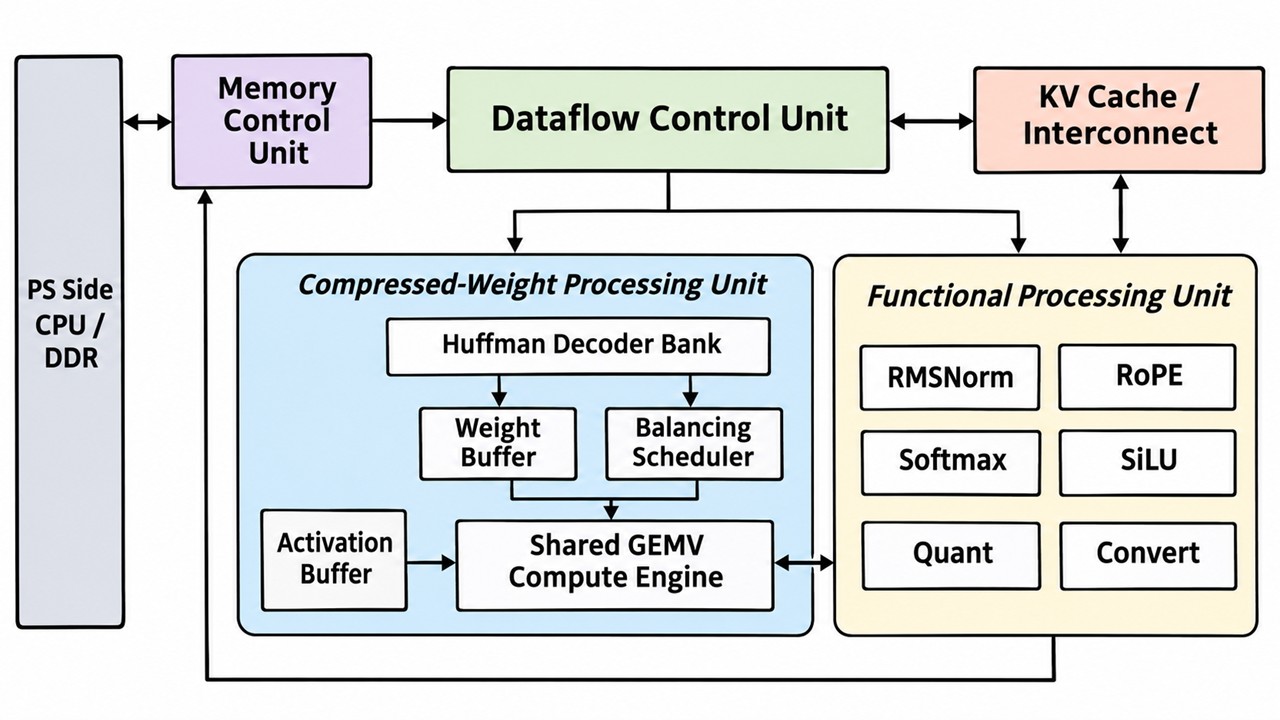}
    \caption{Overall hardware architecture of the proposed 
    HuffEdge accelerator.}
    \label{fig:huffedge_architecture}
\end{figure}

An overview of the proposed HuffEdge hardware architecture is 
illustrated in Fig.~\ref{fig:huffedge_architecture}. The architecture 
consists of four principal components: the Memory Control Unit, 
Dataflow Control Unit, Compressed-Weight Processing Unit, and 
Functional Processing Unit. The Memory Control Unit manages external 
memory transactions through four 64-bit channels, providing an 
aggregate interface width of 256 bits, while the Dataflow Control 
Unit coordinates data movement and computational scheduling. 
The Compressed-Weight Processing Unit integrates 128 parallel 
Huffman decoders, weight and activation buffers, a balancing 
scheduler, and a shared GEMV engine. The Functional Processing Unit 
performs the remaining Transformer operations, including RMSNorm, 
RoPE, Softmax, SiLU, quantization, and numerical format conversion. 
Additionally, the KV cache interface supports the storage and 
retrieval of intermediate key and value representations required 
during autoregressive decoding.

A fundamental design objective of HuffEdge is to minimize the 
additional hardware resources required to exploit entropy-coded 
weights during inference. Rather than relying on complex parallel 
decoding architectures and dedicated computational resources to 
accommodate variable-length weight representations, HuffEdge 
employs lightweight FSM-based Huffman decoders, balanced weight 
packing, and shared computational resources. These techniques aim 
to reduce decoding, buffering, and scheduling overhead while 
sustaining efficient weight delivery to the GEMV engine. 
Consequently, the proposed architecture translates weight 
compression gains into practical memory-bandwidth savings with 
minimal additional hardware complexity.

\subsection{Hardware-Oriented Balanced Weight Packing}

The variable-length nature of Huffman codewords introduces 
variations in the encoded lengths of parallel weight streams, 
even when they contain identical numbers of weight symbols. 
Therefore, directly distributing compressed weights across parallel 
decoding lanes may lead to inefficient memory bandwidth utilization.

\begin{figure}[!t]
    \centering
    \includegraphics[width=\columnwidth]{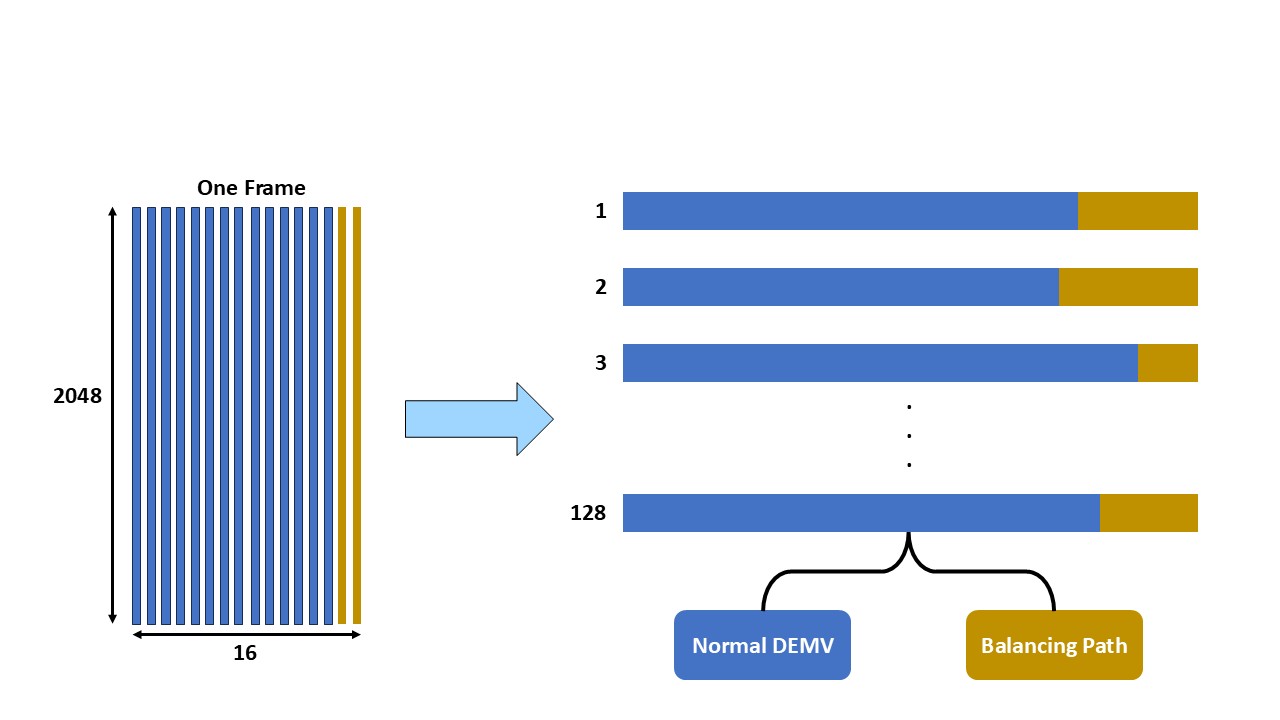}
    \caption{Proposed balanced weight-packing methodology 
    using variable-length balancing segments across 
    parallel decoding lanes.}
    \label{fig:balanced_packing}
\end{figure}

To address this limitation, HuffEdge employs a balanced 
weight-packing methodology, as illustrated in 
Fig.~\ref{fig:balanced_packing}. Each weight frame consists of 
16 output rows and 2048 input features, containing 32,768 quantized 
weights. The first 14 rows are assigned to the normal computational 
path, while the remaining two rows are reserved for workload 
balancing. Accordingly, each of the 128 decoding lanes initially 
receives 224 normal weight symbols.

Let $L_i^{(N)}$ and $L_i^{(B)}$ denote the encoded lengths of 
the normal and balancing segments of the $i$th lane, respectively. 
The resulting lane length is expressed as

\begin{equation}
    L_i = L_i^{(N)} + L_i^{(B)}.
    \label{eq:lane_length}
\end{equation}

As shown in Fig.~\ref{fig:balanced_packing}, the normal weight 
segments (blue) exhibit different encoded lengths across parallel 
lanes. To compensate for these variations, the 4096 reserved weight 
symbols are distributed among the lanes as variable-length balancing 
segments (yellow), aiming to minimize the overall encoded-length 
variation:

\begin{equation}
    \Delta L = \max_i(L_i) - \min_i(L_i).
    \label{eq:lane_length_variation}
\end{equation}

Unlike conventional padding-based approaches, the proposed 
methodology utilizes actual model weights to compensate for 
differences in stream lengths. All operations are performed at 
valid Huffman codeword boundaries, preserving the original 
quantization symbols without clipping, truncation, or artificial 
weight-symbol padding.

To distinguish the normal and balancing segments, an exit code 
is inserted at their boundary in each lane. With a maximum length 
of 12 bits, the exit codes introduce an overhead of at most 1.52\% 
relative to a compressed weight payload averaging 3.08 bits per 
weight. This compact boundary representation limits the additional 
information required for segment identification and enables decoded 
weights to be directed toward their corresponding computational 
paths.

Finally, the compressed streams are interleaved across the 256-bit 
memory interface, with two bits assigned to each decoding lane per 
transfer. By reducing the differences between encoded stream 
lengths, the proposed methodology improves memory bandwidth 
utilization while preserving the compression advantages of 
Huffman coding.

\subsection{Parallel Huffman Decoding Architecture}

HuffEdge employs 128 parallel FSM-based Huffman decoders, each 
consuming two input bits per valid decoding cycle. Unlike 
speculative decoding architectures that evaluate multiple candidate 
codeword boundaries simultaneously, the proposed decoder utilizes 
a compact transition table to determine the next state and decoded 
symbol.

The decoder operation can be expressed as

\begin{equation}
    (S_{t+1}, v_t, q_t) = \mathcal{T}(S_t,b_t),
    \label{eq:huffman_transition}
\end{equation}

where $S_t$ denotes the current decoder state, $b_t$ represents 
the two-bit input, $v_t$ indicates symbol validity, and $q_t$ 
is the reconstructed four-bit weight.

The implemented decoder employs a reloadable 64-entry transition 
table with nine bits per entry. Configuration information is 
broadcast to all decoding lanes, enabling different Huffman 
codebooks to be supported without replicating decoder banks for 
individual weight matrices.

As illustrated in Fig.~\ref{fig:balanced_packing}, each encoded 
stream consists of a normal weight segment (blue) and a balancing 
weight segment (yellow). Although the boundary between these 
segments varies across decoding lanes, the balancing methodology 
minimizes the variation in their total encoded lengths. Distributed 
FIFOs decouple the irregular decoder output rates from the normal 
computational datapath. Upon detecting the exit code, each decoder 
redirects its subsequent decoded weights from the normal GEMV path 
to the balancing path, where they are buffered and scheduled for 
computation.

This organization minimizes the hardware overhead associated with 
variable-length weight decoding and distribution while sustaining 
efficient compressed-weight delivery to the computational units.

\subsection{DSP Chain and Balancing Path Architecture}

\begin{figure}[!t]
    \centering
    \includegraphics[width=\columnwidth]{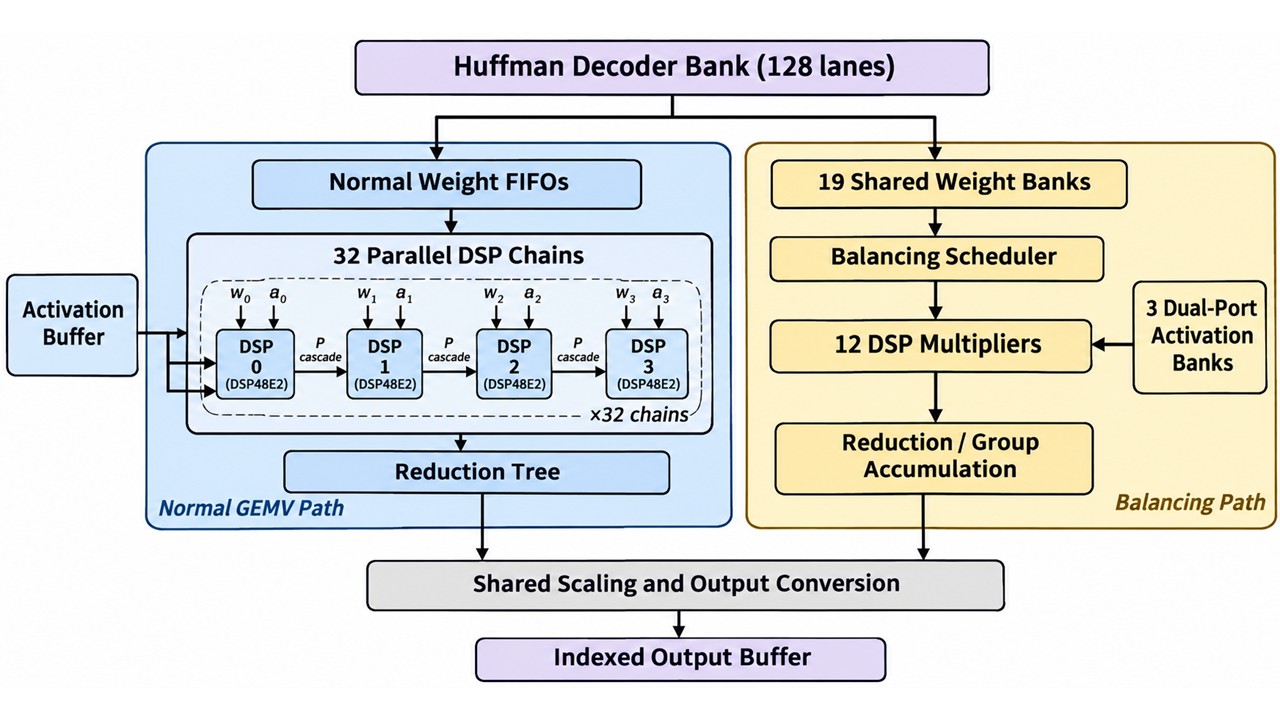}
    \caption{DSP-based GEMV compute engine and lightweight 
    balancing path of the proposed HuffEdge architecture.}
    \label{fig:dsp_balancing}
\end{figure}

As illustrated in Fig.~\ref{fig:dsp_balancing}, HuffEdge employs 
two parallel computational paths to process the decoded weights: 
a normal GEMV path for the main workload and a lightweight 
balancing path for the reserved balancing weights. This organization 
allows the architecture to preserve high computational efficiency 
while avoiding the hardware cost of duplicating the full GEMV 
engine.

\subsubsection{DSP Chain Architecture}

The normal GEMV path is built around 32 parallel DSP chains, 
each containing four cascaded DSP48E2 slices. Within each chain, 
four weight--activation products are accumulated through the 
dedicated cascade connections of the DSP blocks. For the $c$th 
chain, the partial result can be expressed as

\begin{equation}
    P_c = \sum_{j=0}^{3} a_{4c+j}(q_{4c+j}-z),
    \label{eq:dsp_chain}
\end{equation}

where $a$ denotes the activation, $q$ denotes the quantized weight, 
and $z$ is the zero-point. The outputs of the 32 chains are then 
combined by a reduction tree to form the dot product of 128 
weight--activation pairs. Since the quantization group size is 
128, scaling is applied after the group reduction rather than for 
each individual product, which reduces arithmetic overhead and 
simplifies the datapath.

\subsubsection{Balancing Path}

The balancing path processes the decoded weights corresponding 
to the reserved rows used in the balanced packing methodology. 
Instead of reusing a second full-size GEMV engine, HuffEdge employs 
a reduced computational path consisting of 19 shared weight banks, 
a balancing scheduler, and a smaller array of 12 DSP multipliers. 
The balancing scheduler retrieves the balancing weights from the 
shared banks in the required computational order and supplies them 
to the multiplier array. Three dual-port activation banks provide 
the corresponding activation operands.

This reduced-parallelism design is sufficient because the balancing 
weights account for only a small fraction of the total frame 
workload. More importantly, the balanced packing methodology 
distributes these balancing weights such that their processing 
can be efficiently overlapped with the normal GEMV computation. 
As a result, the balancing path introduces almost zero latency 
penalty while requiring substantially fewer hardware resources 
than a second full-parallel GEMV engine.

Finally, both the normal and balancing paths share the scaling 
and output-conversion stages, further reducing the additional 
hardware required to support entropy-coded weight processing. 
Therefore, the overall design achieves a favorable tradeoff 
between computational efficiency and hardware cost, enabling 
Huffman-compressed inference with limited architectural overhead.

\subsection{Resource-Efficient Computational Architecture}

To avoid hardware duplication across different computational 
stages of the Transformer block, HuffEdge employs a shared GEMV 
engine supporting both weight-based linear transformations and 
attention-related matrix--vector operations. The same computational 
resources are reused for the Q, K, V, and O projections, the two 
matrix--vector products within the attention mechanism, and the 
gate, up, and down projections of the FFN.

During attention computation, the eight-bit quantized KV cache 
is transferred directly to the GEMV engine, bypassing the Huffman 
decoding subsystem. The shared arithmetic datapath is dynamically 
configured to accommodate the different operand representations 
and computational requirements of weight projections and attention 
operations.

The remaining Transformer operations are performed by the 
Functional Processing Unit, which incorporates dedicated modules 
for RMSNorm, RoPE, Softmax, SiLU, quantization, and numerical format 
conversion. Intermediate activations are retained in on-chip 
buffers whenever possible to reduce redundant memory accesses.

This organization enables HuffEdge to integrate compressed-weight 
processing into a complete Transformer-block architecture while 
maintaining computational resource efficiency. The shared 
computational architecture follows the resource-minimization 
principles investigated in Hummingbird~\cite{hummingbird}, whereas 
the primary contribution of HuffEdge lies in minimizing the 
additional hardware required for entropy-coded weight processing.

\subsection{Synthesis Results}

The functional processing modules of HuffEdge, including RMSNorm, 
RoPE, Softmax, and SiLU, are implemented using high-level synthesis 
(HLS), while the remaining architectural components are described 
in Verilog HDL. The complete Transformer-block architecture is 
synthesized using Xilinx Vivado 2019.1, targeting the Virtex 
UltraScale XCVU065 FPGA with a clock constraint of 250 MHz. 
Table~\ref{tab:overall_utilization} summarizes the overall FPGA 
resource utilization.

\begin{table}[t]
    \centering
    \caption{Overall FPGA Resource Utilization}
    \label{tab:overall_utilization}
    \renewcommand{\arraystretch}{1.15}
    \setlength{\tabcolsep}{5pt}
    \begin{tabular}{lrrr}
        \hline
        \textbf{Resource} & \textbf{Used} &
        \textbf{Available} & \textbf{Utilization} \\
        \hline
        LUT     & 89,428 & 358,080 & 24.97\% \\
        FF      & 77,235 & 716,160 & 10.78\% \\
        BRAM    & 63.5   & 1,260   & 5.04\%  \\
        DSP48E2 & 194    & 600     & 32.33\% \\
        \hline
    \end{tabular}
\end{table}

The proposed architecture occupies approximately 25\% of the 
available LUTs, 11\% of the flip-flops, 5\% of the BRAM resources, 
and 32\% of the DSP blocks. Table~\ref{tab:hierarchical_utilization} 
presents the resource utilization of the principal architectural 
components.

\begin{table}[t]
    \centering
    \caption{Resource Utilization by Architectural Component}
    \label{tab:hierarchical_utilization}
    \renewcommand{\arraystretch}{1.15}
    \setlength{\tabcolsep}{4pt}
    \begin{tabular}{p{0.44\columnwidth}rrr}
        \hline
        \textbf{Component} & \textbf{LUT} &
        \textbf{FF} & \textbf{DSP} \\
        \hline
        Compressed-Weight Processing Unit & 58,691 & 48,020 & 16 \\
        GEMV Compute Engine               & 2,144  & 4,552  & 128 \\
        Attention Processing Controller   & 8,630  & 10,893 & 0 \\
        Shared Affine Processing Unit     & 996    & 119    & 8 \\
        Functional Processing Unit        & 9,366  & 8,206  & 33 \\
        \hline
    \end{tabular}
\end{table}

The compressed-weight processing unit accounts for the largest 
portion of LUT and FF utilization due to the requirements of 
parallel decoding, distributed buffering, balancing, and scheduling. 
Nevertheless, it requires only 16 DSP blocks, including the 12 DSPs 
allocated to the balancing path. The GEMV compute engine accounts 
for approximately 66\% of the total DSP utilization, while the 
attention processing controller requires no dedicated DSP blocks 
owing to the reuse of the existing computational resources. 
The functional processing unit, comprising RMSNorm, RoPE, Softmax, 
and SiLU, requires 33 DSP blocks.

\section{Conclusion}

This paper presented HuffEdge, a hardware--software co-designed 
FPGA accelerator for memory-bound LLM inference. The proposed 
framework integrates entropy-regularized GPTQ, knowledge 
distillation, and Huffman coding to reduce weight storage and 
memory bandwidth requirements while preserving the underlying 
4-bit computational representation. Experimental results on 
Llama-3.2-1B demonstrate an average encoding length of 3.08 bits 
per weight, corresponding to a 23\% reduction in weight payload 
compared with conventional 4-bit quantization, while achieving 
a WikiText-2 perplexity of 12.38.

At the hardware level, balanced weight packing, lightweight 
parallel FSM-based Huffman decoders, and a reduced-parallelism 
balancing datapath address the irregularity of variable-length 
weight representations with limited additional hardware 
overhead. The complete Transformer-block architecture was 
synthesized under a 250 MHz clock constraint, utilizing 
89,428 LUTs, 77,235 FFs, and 194 DSP blocks. These results 
highlight the potential of jointly optimizing weight 
compressibility, compressed data organization, and computational 
resource allocation for efficient LLM deployment on 
resource-constrained FPGAs.

\bibliographystyle{IEEEtran}
\bibliography{latex}

\end{document}